\documentclass[11pt,a4paper]{article}
\usepackage[T1]{fontenc}
\usepackage{lmodern}
\usepackage[margin=25mm]{geometry}
\usepackage{amsmath,amssymb,amsthm}
\usepackage{booktabs}
\usepackage{enumitem}
\usepackage{needspace}
\usepackage{microtype}
\usepackage[colorlinks=true,linkcolor=blue,citecolor=blue,urlcolor=blue]{hyperref}
\usepackage{bookmark}
\hypersetup{pdftitle={Uniqueness of toric supersymmetric AdS5 black holes with hidden symmetry},
pdfauthor={Sergei G. Ovchinnikov},
pdfsubject={Near-horizon rigidity of toric Kahler bases}}
\allowdisplaybreaks[2]
\numberwithin{equation}{section}
\newcommand{\dd}{\mathrm d}
\newcommand{\tr}{\operatorname{tr}}
\newcommand{\Ob}{\mathcal O}
\newcommand{\RF}{\mathcal R}
\newcommand{\EE}{\mathcal E}
\newcommand{\NH}{\mathrm{NH}}

\newcommand{\vol}{\operatorname{vol}}
\newcommand{\tw}{\phi^{\mathrm{tw}}}
\newcommand{\Lie}{\mathcal L}

\newtheorem{theorem}{Theorem}
\newtheorem{proposition}{Proposition}
\newtheorem{lemma}{Lemma}
\newtheorem{corollary}{Corollary}
\theoremstyle{remark}

\title{Uniqueness of toric supersymmetric AdS$_5$ black holes\\
with hidden symmetry}
\author{Sergei G.~Ovchinnikov}
\date{}
\makeatletter
\renewcommand{\@maketitle}{%
  \begingroup
  \centering
  {\LARGE \@title\par}
  \vspace{1em}
  {\large \@author$^{a,b}$\par}
  \vspace{0.8em}
  {\small\itshape
  $^{a}$Institute of Theoretical and Mathematical Physics,\\
  Lomonosov Moscow State University, Moscow 119991, Russia\par
  \vspace{0.25em}
  $^{b}$HSE University, 6 Usacheva str., Moscow 119048, Russia\par}
  \vspace{0.35em}
  {\small E-mail: \href{mailto:sovchinnikov@itmp.msu.ru}{\texttt{sovchinnikov@itmp.msu.ru}}\par}
  \endgroup
  \vspace{0.15em}}
\makeatother
\begin{document}
\maketitle

\begin{abstract}
We consider toric supersymmetric solutions of five-dimensional
minimal gauged supergravity that are timelike outside a smooth
horizon with compact cross-sections. We prove that if the K\"ahler
base admits a conformal Killing--Yano (CKY) 2-form independent of
its K\"ahler form, the solution is locally isometric to the
supersymmetric Chong--Cveti\v c--L\"u--Pope (CCLP) black hole or
its near-horizon geometry. For enhanced $SU(2)\times U(1)$
near-horizon symmetry we additionally assume an analytic horizon.

The CKY form automatically inherits both rotations. Horizon
regularity and supersymmetry force the base to be of Calabi type,
so the separability assumed in earlier uniqueness theorems follows
from the hidden symmetry hypothesis.

For the CCLP black hole with unequal rotations and a smooth
half-BPS topological soliton, we also recover the CKY form on
the base from the generalised closed CKY 2-form of the spacetime
and the supersymmetric data.
\end{abstract}

\section{Introduction}\label{sec:introduction}
\begingroup
\linespread{0.97}\selectfont

The classification of supersymmetric black holes in asymptotically
AdS spacetimes remains an open problem even in five-dimensional
minimal gauged supergravity. In this theory, the first supersymmetric
AdS$_5$ black hole, discovered by Gutowski and Reall~\cite{GR04},
has equal angular momenta and belongs to the more general family of
solutions of Chong, Cveti\v c, L\"u and Pope (CCLP)~\cite{CCLP} with
two independent angular momenta. Assuming two commuting rotational
symmetries and a smooth horizon with compact cross-sections, Kunduri,
Lucietti and Reall~\cite{KLR07} showed that the near-horizon geometry
must be locally that of a supersymmetric CCLP black hole. This leaves
open the possibility that distinct supersymmetric black holes share
the same near-horizon geometry, even though their conserved charges
at infinity may differ.

The regularity of the horizon places important restrictions on this
possibility. In a family of
supersymmetric solutions constructed numerically~\cite{BKN18,BKN18b},
varying the squashing of the three-sphere at the conformal boundary
changes the conserved charges while leaving the horizon geometry
fixed. However, the squared length of a rotational Killing field
fails to be twice differentiable at the horizon of the deformed
solutions~\cite{LO21}. Smoothness therefore rules out this
deformation.

Boundary deformations are also of interest in holography. Colombo,
Dimitrov, Martelli and Zaffaroni~\cite{CDMZ25,CDMZ25b} used
equivariant localisation to compute
the supersymmetric on-shell action from toric data. For complex
Euclidean black hole saddles with squashed boundaries, Park~\cite{Park26}
related this action to the supersymmetric index. Cassani and
Turetta~\cite{CT26} proposed a localisation formula that includes
higher-derivative corrections. It remains open which boundary
geometries admit a real Lorentzian black hole with a smooth
supersymmetric horizon.

Where the supersymmetric Killing field is timelike, spacetime
fibres over a four-dimensional K\"ahler base~\cite{GG03}. Even in
the toric case, the base metric obeys a nonlinear sixth-order equation
in two variables~\cite{CLM16,LNO22}.
A smooth horizon appears as a curvature singularity of the base~\cite{LNO22}.
The near-horizon limit fixes the leading behaviour, but uniqueness also
requires control of subleading terms. For a review of extremal horizons and
black hole uniqueness, see~\cite{Luc26}.

The present work continues a programme initiated in~\cite{LO21} to
classify supersymmetric black holes by exploiting the constraints
imposed by horizon regularity, without making assumptions about the
asymptotic geometry. For solutions with $SU(2)$ symmetry that are
timelike outside an analytic horizon, it was shown in~\cite{LO21}
that the only possibilities are the Gutowski--Reall black hole and
its near-horizon geometry. With two commuting rotational symmetries,
the corresponding uniqueness result was established first for
K\"ahler bases of Calabi type~\cite{LNO22} and subsequently for the
more general class of separable bases~\cite{LNO24}.
Whether toric symmetry alone suffices for uniqueness
remains open. For a separable base one can choose coordinates in which
the metric depends on two functions, each of a single variable.\footnote{More
precisely, separability requires orthogonal coordinates on the orbit space
in which the moment maps are affine in each coordinate separately
\cite[Definition~3]{LNO24}.}

Hidden symmetries can single out such coordinates. In Kerr, the
symmetry responsible for the Carter constant is encoded in a
conformal Killing--Yano (CKY) 2-form whose eigenvalues distinguish
the radial and angular coordinates~\cite{FKK17}. The charged CCLP spacetime admits a
generalised principal tensor of this kind, with torsion determined
by the Maxwell field~\cite{KKY,Wu}.

The K\"ahler base of the supersymmetric CCLP black hole also
admits an ordinary CKY 2-form independent of its K\"ahler form.
For unequal rotations, we show in Appendix~\ref{app:recovery}
how to recover this Calabi CKY form from the spacetime tensor
and the supersymmetric data. The same supersymmetric CCLP
family also contains a smooth half-BPS topological
soliton~\cite{CGLP05,CLM16}. In this case, our construction
recovers the orthotoric CKY form on its K\"ahler base.

Does this hidden symmetry of the base alone suffice for
black-hole uniqueness? Each of the three separable families admits a
hamiltonian 2-form obtained by adding a multiple of the K\"ahler form
to a self-dual CKY 2-form so that the sum is closed~\cite{LNO24,ACG03}.
Such a \emph{hamiltonian completion} need not exist in general.
On a toric base with a regular axis, requiring only an additional
invariant CKY 2-form doubles the number of local families from
three to six~\cite{Ov25}.

\Needspace{7\baselineskip}
\begin{theorem}\label{thm:main}
Any supersymmetric toric solution to five-dimensional minimal gauged
supergravity that is timelike outside a smooth horizon with compact
cross-sections and whose K\"ahler base admits a non-trivial CKY
2-form is locally isometric to the supersymmetric CCLP black hole
or its near-horizon geometry. In the case of an enhanced
$SU(2)\times U(1)$ near-horizon symmetry, the horizon is assumed analytic.
\end{theorem}

We use the toric symmetry of \cite[Section~2.2]{LNO22}. The complete
supersymmetric Killing field generates the horizon and commutes with
both axial Killing fields. The conclusion is local on the connected
regular timelike exterior adjoining this horizon and leaves global
identifications open. The CKY form is real and $C^2$ on the exterior base, including
its smooth axes. It need not extend to the horizon.
Non-triviality means linear independence from the K\"ahler form over
$\mathbb R$ on $B_0$, the regular base component adjoining the
horizon (Section~\ref{sec:supergravity}).

The CKY form automatically inherits both rotations.
Corollary~\ref{cor:invariance} removes the invariance assumption
on the self-dual CKY form in~\cite[Theorem~1]{Ov25} whenever the
self-dual Weyl tensor is nonzero somewhere. A smooth horizon
guarantees this condition (Section~\ref{sec:limit}).
Horizon regularity and supersymmetry then force the base to be
of Calabi type throughout $B_0$ (Proposition~\ref{prop:calabi}),
so the CKY form admits a hamiltonian completion. Only the final
application of the Calabi-type uniqueness theorem~\cite{LNO22}
requires analyticity in the case of enhanced near-horizon symmetry.

Up to scale, the near-horizon geometry fixes the squared norm $q$
of the self-dual CKY form throughout $B_0$. By
Proposition~\ref{prop:normpolynomial}, $q$ is at most quadratic
in the moment maps, which we normalise to vanish linearly at
the horizon. The limiting Weyl tensor fixes the leading direction
of the form up to sign, and the CKY equation determines its leading
amplitude up to scale. Since $q$ vanishes quadratically, its
leading term determines the entire polynomial. Only the Calabi-type
and parabolic families have this polynomial. In the parabolic
case the horizon also fixes the angular metric function on an
interval. The sixth-order equation then forces the scalar curvature
of the base to vanish, in conflict with timelike supersymmetry.

Section~\ref{sec:preliminaries} reviews the timelike supersymmetry
equations and CKY forms on toric K\"ahler bases. In
Section~\ref{sec:proof} we prove Theorem~\ref{thm:main}, with the
curvature calculations collected in Appendix~\ref{app:curvature}.
We conclude with a discussion in Section~\ref{sec:discussion},
drawing on the relation between spacetime and base hidden symmetries
established in Appendix~\ref{app:recovery}.
\par\endgroup

\section{Supersymmetric toric solutions and CKY forms}
\label{sec:preliminaries}

\subsection{Supersymmetric solutions and toric K\"ahler geometry}
\label{sec:supergravity}

We follow the conventions of \cite{LNO22,LNO24}. Let $(M,g,F)$ be a
supersymmetric solution to minimal gauged supergravity in five
dimensions, with AdS length $\ell$. On a region where the
supersymmetric Killing field $V$ is timelike, the metric takes the
local form
\begin{equation}\label{eq:5d}
 g=-f^2(\dd t+\omega)^2+f^{-1}h,\qquad
 V=\partial_t,\qquad f>0.
\end{equation}
Here $h$ is a K\"ahler metric on the four-dimensional base $B$, and
$f,\omega,h$ are independent of $t$. We denote its K\"ahler form by
$J$ and choose the orientation so that $J$ is anti-self-dual (ASD).
Its Ricci form and scalar curvature are denoted by $\RF$ and $R$,
respectively. Supersymmetry fixes
\begin{equation}\label{eq:scalar}
 f^{-1}=-\frac{\ell^2}{24}R,\qquad
 G^+=-\frac{\ell}{2}\RF^+,\qquad
 \RF^+=\RF-\frac{R}{4}J,
\end{equation}
where $G^\pm=\tfrac12 f(\dd\omega\pm\star_4\dd\omega)$.
In particular, $R<0$ throughout the regular timelike region.

The one-form $\omega$ is reconstructed from
\begin{equation}\label{eq:omegareconstruction}
 \dd\omega=f^{-1}(G^++G^-),\qquad
 \dd\bigl[f^{-1}(G^++G^-)\bigr]=0 .
\end{equation}
The second equation is the integrability condition $\dd^2\omega=0$.
Supersymmetry and the Maxwell equation fix $G^+$ and the component of
$G^-$ along $J$ in terms of the K\"ahler curvature. The remaining
components of $G^-$ obey a first-order system obtained from this
closure condition, whose local compatibility condition is the
curvature constraint\footnote{The equations for
$G^-$ may admit homogeneous solutions, so the base need not fix
$\dd\omega$ uniquely. For fixed $\dd\omega$, $\omega$ is determined
up to a closed 1-form, locally exact and absorbed by redefining~$t$.}
\begin{align}
 \lambda_1&=\frac12\nabla^2R+\frac23R_{ab}R^{ab}-\frac13R^2,
       \label{eq:lambdaone}\\
 \EE[h]&:=\nabla^2\lambda_1+
                  \nabla^a(R_{ab}\nabla^bR)=0 .\label{eq:master}
\end{align}
All derivatives and contractions in these equations use $h$.
Equation~\eqref{eq:master} is fourth order in the curvature and
sixth order in the metric. The two conditions on the K\"ahler base
used in the uniqueness proof, $R<0$ and $\EE[h]=0$, are together
necessary and sufficient for the local existence of a supersymmetric
solution of the timelike class~\cite[Section~2]{CLM16}.

We assume an effective torus action generated by commuting axial
Killing fields $m_i$, normalised to have $2\pi$-periodic orbits. The
action preserves the supersymmetric data and commutes with $V$.
On the base it is hamiltonian, with fixed moment maps $x_i$:
\begin{equation}\label{eq:momentmaps}
 \iota_{m_i}J=-\dd x_i.
\end{equation}
Away from the axes the two rotations are independent, and $x_1,x_2$
give local coordinates on the space of torus orbits. In the
corresponding symplectic coordinates $(x_i,\varphi^i)$ we have
\begin{equation}\label{eq:toric}
 \begin{split}
 h&=G^{ij}\dd x_i\dd x_j+G_{ij}\dd\varphi^i\dd\varphi^j,
       \qquad J=\dd x_i\wedge\dd\varphi^i,\\
 G_{ij}&=h(m_i,m_j),\qquad
 G^{ij}=(G^{-1})^{ij}
       =\frac{\partial^2\mathrm g}{\partial x_i\partial x_j},
       \qquad m_i=\partial_{\varphi^i}.
 \end{split}
\end{equation}
Here $\mathrm g$ is the symplectic potential. We denote by $B_0$
the connected component of $\{\det G>0\}$ adjoining the chosen
horizon. The moment maps are defined throughout $B$, with no
assumption of global injectivity on the orbit space. On the axes
$\det G=0$ and the angles degenerate, but the moment maps remain
smooth. We impose regularity there in smooth local coordinates.

A change of torus generators induces an affine transformation of the
moment maps:
\begin{equation}\label{eq:affinemomentmaps}
 \widetilde m_i=M_i{}^j m_j,\qquad
 \widetilde x_i=M_i{}^j x_j+c_i,
\end{equation}
where $M_i{}^j$ and $c_i$ are constant. Changes of the physical
$2\pi$-periodic torus basis have $M\in\mathrm{GL}(2,\mathbb Z)$,
whereas local canonical coordinates may use
$M\in\mathrm{GL}(2,\mathbb R)$.

\subsection{CKY forms and the six geometric families}
\label{sec:twistors}

A real $C^2$ 2-form $\chi$ is a CKY form (also called a twistor
2-form) if
\begin{equation}\label{eq:cky}
 \nabla_a\chi_{bc}
 =\frac13(\dd\chi)_{abc}
 +\frac13\bigl(h_{ab}\zeta_c-h_{ac}\zeta_b\bigr),
 \qquad \zeta_c=\nabla^d\chi_{dc}.
\end{equation}
On a smooth Riemannian base, any $C^2$ CKY form is in fact
smooth.\footnote{Let $\mathcal D$ be the CKY operator in
\eqref{eq:cky}. Then $\mathcal D^*\mathcal D\chi=0$ is elliptic,
with principal part $-\tfrac23h^{ab}\partial_a\partial_b$ on each
component \cite[eq.~(2.8)]{Sem02}, so interior elliptic regularity
gives $\chi\in C^\infty$. This applies also at smooth axes in
regular coordinates; no extension through the horizon is implied.}

The self-dual (SD) and anti-self-dual (ASD) parts $\chi^+$ and
$\chi^-$ of $\chi$ each satisfy \eqref{eq:cky}. We denote the SD
part by $\tw=\chi^+$.

On the set where $\tw\ne0$, write $\tw=e^\mu I$, where $e^\mu$
is its norm and $I$ is a unit SD 2-form, with the normalisation
\begin{equation}\label{eq:norm}
 I_{ab}I^{ab}=4,\qquad I\wedge I=2\vol_h,\qquad
 q:=e^{2\mu}=\frac14\phi^{\mathrm{tw}}_{ab}\phi^{\mathrm{tw}\,ab}.
\end{equation}
Indices are raised with $h$ unless another metric is specified.
The function $q$ is smooth even at zeros of the form, although
$\mu$ and $I$ need not be.

An equivalent formulation of the CKY equation is that
\begin{equation}\label{eq:opposite}
 \widetilde h=e^{-2\mu}h,\qquad
 \widetilde J=e^{-2\mu}I
\end{equation}
define a K\"ahler structure of the opposite orientation
\cite{Pon92}; see also \cite[Lemma 2]{ACG03}.
In particular, $\dd(e^{-2\mu}I)=0$.

The conformally related K\"ahler structure also constrains the
direction of the CKY form through the Weyl tensor. To state this
precisely, recall that in four dimensions the Hodge star splits
the 2-forms into the three-dimensional SD and ASD spaces
$\Lambda^\pm=\{\alpha:\star_4\alpha=\pm\alpha\}$.
The Weyl operator commutes with the Hodge star, so in our convention
\begin{equation}\label{eq:weyloperator}
 (W\cdot\alpha)_{ab}=\frac12W_{ab}{}^{cd}\alpha_{cd},\qquad
 W=\begin{pmatrix}W^+&0\\0&W^-\end{pmatrix}
 \quad\text{on }\Lambda^+\oplus\Lambda^-.
\end{equation}
Each block $W^\pm$ is a symmetric, trace-free $3\times3$ operator,
called a half-Weyl operator \cite[Section 1.2]{ACG13}.
The mixed SD--ASD blocks of the full curvature operator are
determined by the trace-free Ricci tensor.

\begin{proposition}[Weyl eigendirection of an SD CKY form]
\label{prop:weyldirection}
Let $h$ be a K\"ahler metric with ASD K\"ahler form $J$, admitting
a nonvanishing SD CKY form $\tw=e^\mu I$. Wherever $W^+\ne0$,
\begin{equation}\label{eq:ckyweyldirection}
 W^+I=2wI,\qquad
 W^+\big|_{I^\perp}=-w\,\mathbf1,\qquad w\ne0,
\end{equation}
where $I^\perp$ is the orthogonal complement of $I$ in $\Lambda^+$.
Thus the CKY form spans the unique simple eigendirection of $W^+$.
\end{proposition}

\begin{proof}
For a K\"ahler geometry, its K\"ahler form is an eigenform of the
half-Weyl operator on the subspace containing it. The corresponding
eigenvalue is $1/6$ of its scalar curvature, while the other two
are both $-1/12$ of that curvature. Thus the K\"ahler form
spans a simple eigenline wherever that scalar curvature is nonzero
\cite[Section 1.2]{ACG13}.

Applying this statement to the conformally related K\"ahler structure
$(\widetilde h,\widetilde J)$ in \eqref{eq:opposite}, whose K\"ahler
form $\widetilde J$ is SD, gives eigenvalues
$\widetilde R/6,-\widetilde R/12,-\widetilde R/12$ for
$\widetilde W^+$. Here $\widetilde R$ is the scalar curvature of
$\widetilde h$. Conformal rescaling gives
\[
 \widetilde W^+=e^{2\mu}W^+,\qquad
 \widetilde R\ne0\quad\Longleftrightarrow\quad W^+\ne0,
\]
and preserves the eigendirections. Since $\widetilde J$ and $\tw$
are proportional, \eqref{eq:ckyweyldirection} follows with
$w=e^{-2\mu}\widetilde R/12$.
\end{proof}

Since $R<0$ by \eqref{eq:scalar}, the ASD K\"ahler form $J$ spans
the simple eigenline of $W^-$. The same Weyl argument applied to
$\chi^-$ therefore gives $\chi^-=aJ$. Substituting $aJ$ in
\eqref{eq:cky} and contracting with $J^{bc}$ gives $\dd a=0$
because $J$ is parallel. Thus $a$ is constant on $B_0$.

The CKY form in Theorem~\ref{thm:main} is independent of $J$, so
its SD part $\tw$ is nonzero somewhere on $B_0$. To apply the
classification of~\cite{Ov25} we must show that $\tw$ inherits the
two rotational symmetries.

\begin{corollary}[Automatic torus invariance]\label{cor:invariance}
On a connected oriented Riemannian four-manifold with an isometric
$U(1)^2$ action, every real SD CKY 2-form is torus-invariant if
$W^+$ is nonzero at some point.
\end{corollary}

\begin{proof}
By Andrada, Barberis and Moroianu~\cite[Proposition~3.11]{ABM16},
two linearly independent SD CKY 2-forms would force $W^+$ to vanish
identically. Thus any nonzero solution $\tw$ spans the space of
real SD CKY 2-forms.

Let $\Phi_i(\alpha)$ denote the rotation through an angle $\alpha$
generated by $m_i$. This isometry preserves both the Hodge star and
the CKY equation \eqref{eq:cky}, so $\Phi_i(\alpha)^*\tw$ is again
an SD CKY form. By linearity, differentiating at $\alpha=0$ shows
that $\Lie_{m_i}\tw$ is also a solution. It must therefore be a
constant multiple of $\tw$. Integrating along the orbit gives
\[
 \Lie_{m_i}\tw=c_i\tw,\qquad
 \Phi_i(\alpha)^*\tw=e^{c_i\alpha}\tw,\qquad c_i\in\mathbb R.
\]
A full rotation is the identity, so $e^{2\pi c_i}=1$. Since $c_i$
is real, $c_i=0$ for both rotations.
\end{proof}

Thus on a connected toric K\"ahler surface with a nonempty axis
and $W^+\not\equiv0$, the local classification
of~\cite[Theorem~1]{Ov25} applies to every non-trivial SD CKY
2-form.\footnote{The curvature condition matters
for invariance. On flat $\mathbb C^2$, oriented so that $J$ is ASD,
$\operatorname{Re}(\dd z_1\wedge\dd\bar z_2)$ is parallel and SD,
but changes sign under the rotation $z_1\mapsto-z_1$.}

We now recall the classification for an invariant form. Regularity
of the axes excludes the component with two angular legs
\cite[Proposition~2]{Ov25}, giving
\begin{equation}\label{eq:angularlegs}
 \iota_{m_1}\iota_{m_2}\tw=0.
\end{equation}
Where $\tw\ne0$, the classification gives local coordinates
$(\xi,\eta,\Psi,\Phi)$ in which the metric and K\"ahler form are
\begin{equation}\label{eq:canonicalmetric}
 \begin{split}
 h={}&e^\mu\left(\frac{\dd\xi^2}{F(\xi)}
                        +\frac{\dd\eta^2}{G(\eta)}\right)\\
 &+e^{-\mu}\left[F(\xi)(x_\xi\dd\Psi+y_\xi\dd\Phi)^2
                  +G(\eta)(x_\eta\dd\Psi+y_\eta\dd\Phi)^2\right],\\
 J={}&\dd(x\dd\Psi+y\dd\Phi),
 \end{split}
\end{equation}
where $F(\xi)$ and $G(\eta)$ are arbitrary positive functions,
$x_\xi=\partial_\xi x$, and similarly for the other derivatives.
The functions $x(\xi,\eta)$ and $y(\xi,\eta)$ are moment maps for
$\partial_\Psi$ and $\partial_\Phi$, respectively. In these coordinates
the SD CKY form is
\begin{equation}\label{eq:canonicalcky}
 \tw=e^\mu\left[
 \dd\xi\wedge(x_\xi\dd\Psi+y_\xi\dd\Phi)
 -\dd\eta\wedge(x_\eta\dd\Psi+y_\eta\dd\Phi)\right].
\end{equation}
The six possible choices of $(x,y,e^{2\mu})$ are listed in
Table~\ref{tab:families}, up to a constant normalisation of the form
and an invertible affine change of moment maps. The canonical
coordinates are used on patches where their Jacobian and
$e^{2\mu}$ are nonzero.

\begin{table}[ht]
\centering
\renewcommand{\arraystretch}{1.5}
\begin{tabular}{llll}
\toprule
Family & $x(\xi,\eta)$ & $y(\xi,\eta)$ & $e^{2\mu}$\\
\midrule
Product-toric & $\xi$ & $\eta$ & $1$\\
Calabi type & $\xi$ & $\xi\eta$ & $x^2$\\
Orthotoric & $\xi+\eta$ & $\xi\eta$ & $|x^2-4y|$\\
\addlinespace[5pt]
Parabolic & $\dfrac1{\eta-\xi}$ & $\dfrac{\eta}{\eta-\xi}$ & $x^2$\\
\addlinespace[5pt]
Elliptic & $\dfrac{\eta+\xi}{\eta-\xi}$ & $\dfrac{\eta\xi-1}{\eta-\xi}$
 & $|x^2+y^2-1|$\\
\addlinespace[5pt]
Hyperbolic & $\dfrac1{\eta-\xi}$ & $\dfrac{\xi\eta}{\eta-\xi}$ & $|4xy+1|$\\
\bottomrule
\end{tabular}
\caption{Canonical moment maps and squared norms of the invariant
SD CKY form. The parabolic family is also called conformally
orthotoric.}
\label{tab:families}
\end{table}

\Needspace{7\baselineskip}
All six families in Table~\ref{tab:families} depend on two arbitrary
functions of one variable. Only in the first three canonical forms
are the moment maps affine in each of $\xi,\eta$ separately, as
required by the separability condition of~\cite[Definition~3]{LNO24}.
The Calabi-type and parabolic families have the same squared norm
$q=x^2$ in their respective moment maps, but differ in whether
$\tw$ admits a hamiltonian completion.

A hamiltonian 2-form on a K\"ahler surface is a closed,
$J$-invariant 2-form whose SD part is a CKY form
\cite[Definition 4]{ACG03}. Here $J$-invariance means
$\phi^{\mathrm{ham}}(JX,JY)=\phi^{\mathrm{ham}}(X,Y)$.
For the specified nontrivial form $\tw$, a hamiltonian completion
therefore amounts to finding a local function $\sigma$ such that
\begin{equation}\label{eq:completion}
 \phi^{\mathrm{ham}}=\tw+\sigma J,\qquad
 \dd\phi^{\mathrm{ham}}=0.
\end{equation}
The first three families in Table~\ref{tab:families}, namely
product-toric, Calabi type and orthotoric, admit this completion;
the displayed CKY forms of the parabolic, elliptic and hyperbolic
families do not \cite[Section 4]{Ov25}.

The obstruction is the component of the primitive Ricci form
perpendicular to $\tw$,
\begin{equation}\label{eq:obstruction}
 \Ob_{ab}=\RF^+_{ab}
 -\frac{\RF^+_{cd}\phi^{\mathrm{tw}\,cd}}{4q}\,
             \phi^{\mathrm{tw}}_{ab}.
\end{equation}
On $\{\tw\ne0\}$, condition $\Ob=0$ is equivalent to the existence
of the completion \eqref{eq:completion} \cite[Lemma 1]{Ov25}.
Thus Ricci alignment determines when the specified CKY form gives
rise to a hamiltonian 2-form. By \eqref{eq:scalar}, wherever
$G^+\ne0$ this is equivalent to requiring that $\tw$ be aligned
with the SD part of $f\dd\omega$.

The preceding formulas describe the geometry locally on the set
where $\tw\ne0$. In particular, the construction of the chart
\eqref{eq:canonicalmetric} uses the normalised form
$I=e^{-\mu}\tw$ and is not defined at its zeros. We must therefore
check that the quadratic expressions for $q$ in Table~\ref{tab:families}
extend across the zero set and have the same coefficients throughout
the connected region $B_0$. The following proposition establishes
this extension of the norm identity, without assuming that the
canonical chart itself extends.

\begin{proposition}[Quadratic norm on the connected base]
\label{prop:normpolynomial}
Let $\tw$ be the invariant $C^2$ SD CKY form on the smooth toric
K\"ahler base described above, and fix the moment maps $x_i$ on
$B_0$. There is a single real polynomial $Q$ of degree at most two
such that
\begin{equation}\label{eq:globalnormpolynomial}
 q=Q(x_1,x_2)=a+b_i x_i+c_{ij}x_i x_j
 \qquad\text{on }B_0,
\end{equation}
where $a$, $b_i$ and $c_{ij}=c_{ji}$ are constants. If $\tw$ is
not identically zero on $B_0$, then $Q$ is nonzero and the zero
set of $\tw$ has empty interior in $B_0$.
\end{proposition}

\Needspace{8\baselineskip}
\begin{proof}
In the fixed moment maps, Table~\ref{tab:families} gives
\[
 \partial_{x_i}\partial_{x_j}\partial_{x_k}q=0
\]
on the nonzero set of the form, since affine changes of moment
maps preserve quadraticity. The identity also holds in the
interior of $\{q=0\}$, and smoothness extends it to the remaining
boundary points. Thus $q$ is locally quadratic everywhere on
$B_0$. The local polynomials agree on overlaps, so connectedness
gives a single polynomial $Q$. If the form vanished on an open
subset, $Q$ would vanish on an open set of moment-map values
and hence be identically zero.
\end{proof}

Thus the coefficients of $q$, once determined near the horizon,
cannot change elsewhere in $B_0$, including across zeros of the
form. Neither analyticity of the metric nor global injectivity
of the moment map is required. The proposition does not exclude
zeros on sets with empty interior.

\section{Reduction to Calabi type and proof of uniqueness}
\label{sec:proof}

The new part of the uniqueness argument is a restriction on the
K\"ahler base. We state it separately to make clear what remains
to be proved before the existing Calabi theorem can be applied.

\begin{proposition}\label{prop:calabi}
Under the smooth-horizon assumptions of Theorem~\ref{thm:main},
the CKY form $\chi$ is torus-invariant and the base is locally of
Calabi type throughout $B_0$. The SD part $\tw$ of $\chi$ is
nowhere zero there and admits a local hamiltonian completion.
In particular, $\Ob=0$ on $B_0$, and the same alignment holds at
adjacent smooth axes wherever $\tw\ne0$.
\end{proposition}

No analyticity assumption is needed for this proposition. We first
use the near-horizon geometry to establish torus invariance and
determine the squared norm of the exterior CKY form. We then
exclude the parabolic family and continue the Calabi structure
throughout $B_0$.

\subsection{Torus invariance and the near-horizon limit of the CKY form}
\label{sec:limit}

Choose a connected compact cross-section of the supersymmetric
Killing horizon generated by $V$. We use the compact toric near-horizon
classification \cite{KLR07}, in the unified coordinates of
\cite{LNO22}; the horizon neighbourhood contains smooth axes.
Smoothness of the spacetime horizon supplies boundary data for the
base, even though the base metric itself is singular there. To express
those data, use Gaussian null coordinates $(v,\lambda,y^a)$ with
$V=\partial_v$ and the horizon at $\lambda=0$:
\begin{equation}\label{eq:gnc}
 g=-\lambda^2\Delta^2\dd v^2+2\dd v\,\dd\lambda
       +2\lambda h_a\dd v\,\dd y^a+\gamma_{ab}\dd y^a\dd y^b.
\end{equation}
The functions $\Delta,h_a,\gamma_{ab}$ are smooth at $\lambda=0$;
a superscript $(0)$ denotes their horizon values. For the compact
near-horizon geometries under consideration, $\Delta^{(0)}>0$.
Since $f=\lambda\Delta$, the base is
\begin{equation}\label{eq:basegnc}
 h=\frac{(\dd\lambda+\lambda h_a\dd y^a)^2}{\lambda\Delta}
                       +\lambda\Delta\,\gamma_{ab}\dd y^a\dd y^b.
\end{equation}
The supersymmetric horizon corresponds to a scalar curvature
singularity of the K\"ahler base \cite{LNO22}. K\"ahler--Einstein
bases have constant scalar curvature and are therefore excluded
in the horizon neighbourhood considered here.

The near-horizon scaling is the coordinate substitution
\begin{equation}\label{eq:dilation}
 v_{\mathrm{old}}=\epsilon^{-1}v,\qquad
 \lambda_{\mathrm{old}}=\epsilon\lambda,\qquad
 y^a_{\mathrm{old}}=y^a,\qquad \epsilon>0.
\end{equation}
The near-horizon limit is obtained by taking $\epsilon\to0^+$
with the new coordinates fixed. To see how this acts on the base
metric \eqref{eq:basegnc}, note that
$\dd\lambda_{\mathrm{old}}=\epsilon\dd\lambda$. The substituted
base metric is $\epsilon h_\epsilon$, where
\begin{equation}\label{eq:hepsilon}
 h_\epsilon=
 \frac{[\dd\lambda+\lambda h_a(\epsilon\lambda,y)\dd y^a]^2}
      {\lambda\Delta(\epsilon\lambda,y)}
 +\lambda\Delta(\epsilon\lambda,y)
                    \gamma_{ab}(\epsilon\lambda,y)\dd y^a\dd y^b.
\end{equation}
If $D_\epsilon(\lambda,y)=(\epsilon\lambda,y)$, the same operation
is written $h_\epsilon=\epsilon^{-1}D_\epsilon^*h$.
Smoothness of the Gaussian null data gives smooth convergence
$h_\epsilon\to h_{\NH}$ on compact coordinate patches with
$\lambda>0$. Equivalently, the limit retains the leading terms of
the Gaussian null expansion after the overall factor
$\epsilon$ has been removed.

Two features of the near-horizon geometry will be important below.
Its K\"ahler base is of Calabi type, and its radial moment map is a
fixed linear combination of the two rotational moment maps.

Let $m_1$ and $m_2$ generate the $2\pi$-periodic rotations about the
two axes of the horizon cross-section. We set their moment maps
$x_1,x_2$ to zero on the horizon. Near $\lambda=0$ we have~\cite{LNO22}
\begin{equation}\label{eq:momentnh}
 x_i=\lambda Z_i^{(0)}(y)+O(\lambda^2),\qquad
 G_{ij}=\lambda G_{ij}^{(0)}(y)+O(\lambda^2),
\end{equation}
where $G_{ij}^{(0)}$ is positive definite away from the axes.
The moment maps on the limiting base are therefore
\begin{equation}\label{eq:limitingmoments}
 x_i^{\NH}:=\lim_{\epsilon\to0^+}
                 \epsilon^{-1}D_\epsilon^*x_i
                 =\lambda Z_i^{(0)}(y).
\end{equation}

We use the angular coordinate $\hat\eta$ and parameters $A^2,B^2$
of \cite{LNO22}. Define
\begin{equation}\label{eq:deltas}
 \begin{split}
 \Delta_1(\hat\eta)&=\frac{1+\hat\eta}{2}A^2+
                                  \frac{1-\hat\eta}{2}B^2,\\
 \Delta_2(\hat\eta)&=1-\frac{1+3\hat\eta}{2}A^2-
                                  \frac{1-3\hat\eta}{2}B^2,\\
 G_{\NH}(\hat\eta)&=(1-\hat\eta^2)\Delta_1(\hat\eta).
 \end{split}
\end{equation}
For a compact horizon the parameters satisfy $0<A^2,B^2<1$ and
$\kappa^2(A^2,B^2)>0$, with $\kappa^2$ given in \cite[eq.~(53)]{LNO22}.
In this range $\Delta_1,\Delta_2>0$ on $-1\leq\hat\eta\leq1$,
and $G_{\NH}>0$ in the interior. Taking the positive root $\kappa$, set
\begin{equation}\label{eq:rhonh}
 \rho=\frac{\ell\kappa}{4\Delta_2(\hat\eta)}\lambda.
\end{equation}
We choose the order and signs of the circle generators so that
\begin{equation}\label{eq:explicitmoments}
 x_1^{\NH}=\frac{1-\hat\eta}{A^2}\rho,\qquad
 x_2^{\NH}=\frac{1+\hat\eta}{B^2}\rho.
\end{equation}
In particular, $\rho=\tfrac12(A^2x_1^{\NH}+B^2x_2^{\NH})$.
In Calabi coordinates the limiting base takes the form
\begin{equation}\label{eq:cone}
 \begin{split}
 h_{\NH}&=\frac{\dd\rho^2}{\rho}
  +\rho\left[
     \frac{\dd\hat\eta^2}{G_{\NH}}
     +(\dd\psi+\hat\eta\dd\varphi)^2
     +G_{\NH}\dd\varphi^2\right],\\
 J_{\NH}&=\dd[\rho(\dd\psi+\hat\eta\dd\varphi)].
 \end{split}
\end{equation}
Here the symplectic angles obey
$\dd\psi=A^{-2}\dd\varphi^1+B^{-2}\dd\varphi^2$ and
$\dd\varphi=-A^{-2}\dd\varphi^1+B^{-2}\dd\varphi^2$.
They may differ from the Gaussian null angles by functions of the
non-angular coordinates. Such shifts leave the axial
Killing fields unchanged. We use this fact in
Section~\ref{sec:matching} to compare the squared lengths of axial
vectors without identifying the two sets of angles.

The known SD CKY form on \eqref{eq:cone} is
\begin{equation}\label{eq:INH}
 \begin{split}
 I_{\NH}&=\dd\rho\wedge(\dd\psi+\hat\eta\dd\varphi)
                    -\rho\,\dd\hat\eta\wedge\dd\varphi,\\
 \phi_{\NH}^{\mathrm{tw}}&=\rho I_{\NH},\qquad
 (I_{\NH})_{ab}(I_{\NH})^{ab}=4 .
 \end{split}
\end{equation}

To establish torus invariance of the exterior CKY form, it suffices
by Corollary~\ref{cor:invariance} to find one point of $B_0$ where
$W^+\ne0$. We first show that $W^+_{\NH}\ne0$. By the proof of
Proposition~\ref{prop:weyldirection}, we need only check that
$\widetilde h_{\NH}=\rho^{-2}h_{\NH}$ has nonzero scalar curvature.
This follows directly from \eqref{eq:cone} by radial inversion
$\rho\mapsto1/\rho$, under which
\begin{equation}\label{eq:coneinversion}
 h_{\NH}\mapsto\rho^{-2}h_{\NH}=\widetilde h_{\NH},\qquad
 J_{\NH}\mapsto-\rho^{-2}I_{\NH}.
\end{equation}
The scalar curvature of \eqref{eq:cone} and its pull-back are
\begin{equation}\label{eq:scalarcone}
 \begin{aligned}
 R_{\NH}(\rho,\hat\eta)
   &=-\frac{2+G_{\NH}''(\hat\eta)}{\rho}
    =-\frac{2\Delta_2(\hat\eta)}{\rho},\\
 \widetilde R_{\NH}(\rho,\hat\eta)
   &=R_{\NH}(1/\rho,\hat\eta)
    =\rho^2R_{\NH}(\rho,\hat\eta)<0.
 \end{aligned}
\end{equation}
Hence $W^+_{\NH}\ne0$ and $I_{\NH}$ spans its simple eigenline.

By smooth convergence, $W_\epsilon^+$ is nonzero on any fixed
compact interior patch for sufficiently small $\epsilon>0$.
Since $h_\epsilon=\epsilon^{-1}D_\epsilon^*h$, the original $W^+$
is then nonzero on the image of this patch under $D_\epsilon$.
Corollary~\ref{cor:invariance} gives $\Lie_{m_i}\tw=0$ throughout
$B_0$. The ASD part is a constant multiple of $J$, so the full
form $\chi$ is invariant as well, including at the adjacent axes
by continuity.

We now show that the horizon fixes the squared norm $q$ of the
exterior CKY form throughout $B_0$. By
Proposition~\ref{prop:normpolynomial}, $q$ is at most quadratic in
the moment maps, both of which vanish linearly at the horizon.
If the leading term of $q$ is of order $\lambda^2$, the constant
and linear terms of the polynomial must vanish. The angular
dependence of this leading term then fixes all three quadratic
coefficients.

To establish this behaviour we relate the exterior CKY form to
\eqref{eq:INH}, without assuming that $\tw$ extends smoothly to
the horizon.

\begin{lemma}[Near-horizon determination of the CKY norm]
\label{lem:norm}
After a constant normalisation of the exterior SD CKY form, its
squared norm is
\begin{equation}\label{eq:exactsquare}
 q=\frac14(A^2x_1+B^2x_2)^2\qquad\text{on }B_0.
\end{equation}
In the same normalisation,
\begin{equation}\label{eq:twlimit}
 \phi_0^{\mathrm{tw}}:=
 \lim_{\epsilon\to0^+}\epsilon^{-2}D_\epsilon^*\tw
 =\phi_{\NH}^{\mathrm{tw}},
\end{equation}
with smooth convergence on compact interior patches of the
limiting base.
\end{lemma}

\begin{proof}
We write $\tw=\sqrt q\,I$ wherever $q>0$. The Weyl tensor fixes the
limiting direction of the form. We then determine its amplitude
using the closure condition $\dd(q^{-1}I)=0$ from \eqref{eq:opposite}.

\smallskip
\noindent\textbf{1. Leading behaviour of the squared norm.}\quad
Let $k$ be the lowest degree occurring in the polynomial $Q$ of
Proposition~\ref{prop:normpolynomial}. By \eqref{eq:momentnh},
$D_\epsilon^*x_i=\epsilon x_i^{\NH}+O(\epsilon^2)$ smoothly on
compact interior patches. Hence
\begin{equation}\label{eq:leadingnorm}
 D_\epsilon^*q=\epsilon^k Q_k+O(\epsilon^{k+1}),
 \qquad k\in\{0,1,2\},
\end{equation}
where $Q_k$ is the homogeneous part of degree $k$ evaluated at
$(x_1^{\NH},x_2^{\NH})$. These moment maps vary independently
by \eqref{eq:explicitmoments}, so $Q_k$ cannot vanish identically.
Since $q\geq0$, we can choose a small connected patch on which
$Q_k$ is positive and bounded away from zero.

\smallskip
\noindent\textbf{2. The limiting CKY direction.}\quad
We now show that the direction of the exterior CKY form tends
to that of $I_{\NH}$.
For small $\epsilon>0$, the pull-back of $\tw$ is nonzero on
our patch by \eqref{eq:leadingnorm}. Its unit direction in the
rescaled metric is
\[
 I_\epsilon:=\epsilon^{-1}D_\epsilon^*I,\qquad
 h_\epsilon=\epsilon^{-1}D_\epsilon^*h.
\]
In SD frames chosen smoothly from the metrics, independently of
the CKY direction, $W_\epsilon^+\to W_{\NH}^+$ in $C^\infty$.
By Proposition~\ref{prop:weyldirection}, $I_\epsilon$ spans the
simple eigenline of $W_\epsilon^+$. This line converges smoothly
to the simple eigenline of $W^+_{\NH}$ spanned by $I_{\NH}$.\footnote{For $W=W_\epsilon^+$ with eigenvalues
$(2w,-w,-w)$, the orthogonal projector onto the simple eigenline
is $\Pi=(W+w\mathbf1)/(3w)$, where
$w=\tr(W^3)/\tr(W^2)\to R_{\NH}/12\ne0$. In an orthonormal
SD frame whose first member tends to $I_{\NH}$, normalising the
first column of $\Pi$ gives a smooth unit eigenform tending to $I_{\NH}$.}
By continuity the relative sign is fixed on the connected patch
for all sufficiently small $\epsilon>0$. Choosing the sign of
$\tw$ accordingly, we obtain $I_\epsilon\to I_{\NH}$ smoothly.

\Needspace{8\baselineskip}
\smallskip
\noindent\textbf{3. Determination of the norm polynomial.}\quad
In rescaled variables $\dd(q^{-1}I)=0$ reads
\[
 \dd\left(\frac{I_\epsilon}{\epsilon^{-k}D_\epsilon^*q}\right)=0.
\]
By \eqref{eq:coneinversion}, $\dd(\rho^{-2}I_{\NH})=0$.
Taking the limit and comparing the two closed forms, we obtain
\begin{equation}\label{eq:amplitude}
 \dd(Q_k^{-1}I_{\NH})=\dd(\rho^{-2}I_{\NH})=0
 \quad\Longrightarrow\quad
 \dd\left(\frac{\rho^2}{Q_k}\right)\wedge I_{\NH}=0 .
\end{equation}
Since $I_{\NH}$ is nondegenerate, $\rho^2/Q_k$ is constant.
By \eqref{eq:explicitmoments}, $Q_k$ is homogeneous of degree $k$
in $\rho$, so $k=2$. This exhausts the degree allowed by
Proposition~\ref{prop:normpolynomial}. The leading term therefore
determines the entire norm polynomial.

Rescaling $\tw$ by a positive constant so that $Q_2=\rho^2$, we find
\[
 Q(x_1^{\NH},x_2^{\NH})=\rho^2
 =\frac14(A^2x_1^{\NH}+B^2x_2^{\NH})^2.
\]
Equality on an open set of moment-map values proves
\eqref{eq:exactsquare} throughout $B_0$.

Now $\epsilon^{-2}D_\epsilon^*q\to\rho^2>0$ on every compact
interior patch. The argument for $I_\epsilon$ therefore applies
on all such patches, with the signs agreeing on overlaps. Hence
\[
 \epsilon^{-2}D_\epsilon^*\tw
 =\sqrt{\epsilon^{-2}D_\epsilon^*q}\,I_\epsilon
 \longrightarrow\rho I_{\NH}=\phi_{\NH}^{\mathrm{tw}}.
 \qedhere
\]
\end{proof}

By \eqref{eq:exactsquare}, $q$ is the square of a nonconstant
affine function. Its double zero along a line and rank-one
quadratic part are preserved under invertible affine changes of
moment maps, so Table~\ref{tab:families} leaves only the \emph{Calabi-type}
and \emph{parabolic} families on $B_0\cap\{\tw\ne0\}$.

\subsection{Near-horizon matching in the parabolic family}
\label{sec:matching}

The parabolic metric contains two arbitrary functions $F(\xi)$
and $G(\eta)$. We shall see that $\xi\to-\infty$ at the horizon
while $\eta$ ranges over an open interval. The horizon geometry
therefore fixes the leading growth of $F$ and determines $G$
\emph{exactly} on this interval.

On a parabolic patch with $\eta>\xi$, the moment maps in
Table~\ref{tab:families} and the K\"ahler form are
\begin{equation}\label{eq:paramoments}
 x=\frac{1}{\eta-\xi},\qquad y=x\eta,\qquad
 J=\dd x\wedge\dd\Psi+\dd y\wedge\dd\Phi.
\end{equation}
We shall use $x$ as our radial coordinate. The metric and CKY form are
\begin{align}
 h&=x\left(\frac{\dd\xi^2}{F(\xi)}+\frac{\dd\eta^2}{G(\eta)}\right)
 +x^3\left[F(\xi)(\dd\Psi+\eta\dd\Phi)^2
            +G(\eta)(\dd\Psi+\xi\dd\Phi)^2\right],
 \label{eq:parabolic}\\
 \tw&=x^3\left[\dd\xi\wedge(\dd\Psi+\eta\dd\Phi)
              +\dd\eta\wedge(\dd\Psi+\xi\dd\Phi)\right],
 \qquad q=x^2,
 \label{eq:paratwistor}
\end{align}
where $F,G>0$ and $\tw$ has been normalised by a constant factor.

The Calabi-type and parabolic families have the same CKY norm.
To distinguish them we also need the direction of $\tw$. We encode
this information in a matrix whose entries are polynomial in the
moment maps and can therefore be continued beyond the canonical
coordinate patch. For axial Killing fields $m_j$ with fixed moment
maps $x_j$, define the matrix $T$ by
\begin{equation}\label{eq:Tdefinition}
 \iota_{m_j}\tw=\iota_{T m_j}J=-T^i{}_j\,\dd x_i .
\end{equation}
These contractions determine $\tw$ by \eqref{eq:angularlegs} and
self-duality. On each torus orbit $T$ is the restriction of
$-J^\sharp(\tw)^\sharp$, where $h$ raises one index on each form.
The two endomorphisms commute since $J$ is ASD and $\tw$ is SD.
Hence $T$ is smooth and self-adjoint on $B_0$, with $T^2=q\mathbf1$.

\Needspace{10\baselineskip}
Let $T_{\rm C}$ and $T_{\rm P}$ denote $T$ in the Calabi-type and
parabolic families, respectively, each in the axial basis conjugate
to its canonical moment maps $x,y$.

For the Calabi form $\tw=\rho\,\dd\rho\wedge(\dd\psi+\eta\dd\varphi)
-\rho^2\dd\eta\wedge\dd\varphi$, these moment maps are $x=\rho$,
$y=\rho\eta$. Using \eqref{eq:paramoments} and \eqref{eq:paratwistor}
for the parabolic family, we obtain
\begin{equation}\label{eq:Tmatrices}
 T_{\rm C}(x,y)=\begin{pmatrix}x&2y\\0&-x\end{pmatrix},\qquad
 T_{\rm P}(x,y)=T_{\rm C}(x,y)+
 2\begin{pmatrix}-xy&-y^2\\x^2&xy\end{pmatrix}.
\end{equation}
The matrices differ only by quadratic terms which, as we shall see,
drop out of the near-horizon limit. Even the full limiting SD CKY
form is therefore the same in both families. We must also match the metric.

An affine change of moment maps conjugates $T$ by a constant matrix,
and a constant rescaling of $\tw$ rescales $T$ by the same factor.
In fixed moment maps each entry is thus at most quadratic on each
canonical patch. These patches are dense in $B_0$, so the proof of
Proposition~\ref{prop:normpolynomial} applied entry by entry gives
a single polynomial matrix on $B_0$, fixed by $T$ on \emph{one} patch.

\begin{lemma}[Parabolic angular matching]\label{lem:angular}
Suppose a parabolic patch occurs sufficiently close to the horizon.
Away from the axes one can choose the canonical coordinates so that
$(x,\eta)$ are smooth coordinates on the orbit space up to the horizon,
with
\begin{equation}\label{eq:paracoordlimit}
 x=\frac{\ell\kappa}{4\Delta_2(\hat\eta)}\lambda+O(\lambda^2),
 \qquad \eta=K_\eta\hat\eta+O(\lambda),
\end{equation}
where $K_\eta$ is a nonzero constant. The parabolic metric
\eqref{eq:parabolic} then holds on a product region
$\xi<\xi_0$, $\eta\in I$, where $I$ is an open interval. On this region
\begin{align}
 G(\eta)&=K_\eta^2 G_{\NH}(\eta/K_\eta)=:G_3(\eta),
                   &&\eta\in I, \label{eq:cubicG}\\
 \frac{F(\xi)}{\xi^2}&=1+O(|\xi|^{-1}),
                   &&\xi\to-\infty. \label{eq:radialFasymptotics}
\end{align}
In particular, $G$ is a polynomial of degree at most three on $I$.
\end{lemma}

\begin{proof}
Choose the scale and sign of \eqref{eq:paratwistor} to agree
with Lemma~\ref{lem:norm}.\footnote{For
$(\xi,\eta)\mapsto(a\xi+b,a\eta+b)$, $a>0$, take
$(\Psi,\Phi)\mapsto(a\Psi-b\Phi,\Phi)$ and multiply $F,G$ by
$a$ at the corresponding arguments. This preserves $h,J$ and sends
$(x,y,\tw)\mapsto(x/a,y+bx/a,\tw/a)$. The sign in
\eqref{eq:paratwistor} reverses under
$(\xi,\eta,\Psi,\Phi)\mapsto(-\eta,-\xi,\Psi,-\Phi)$ with $F,G$
interchanged and their arguments reflected.}
Extend $x,y$ as affine combinations of $x_1,x_2$. Then
\eqref{eq:Tmatrices} gives $T=T_{\rm P}(x,y)$ throughout $B_0$.

\smallskip
\noindent\textbf{1. The horizon in the moment maps.}\quad
Equation~\eqref{eq:exactsquare} fixes $x$ up to sign. Both $x$
and $A^2x_1+B^2x_2$ are positive on the given patch, the latter
by \eqref{eq:momentnh} and \eqref{eq:explicitmoments}. Hence
\begin{equation}\label{eq:radialmoment}
 x=\tfrac12(A^2x_1+B^2x_2),\qquad x^{\NH}=\rho .
\end{equation}
Thus $x$ vanishes linearly at the horizon and its generator
$m_\Psi=\partial_\Psi$ is $\partial_\psi$ on the limiting base.

For the angular coordinate $\eta=y/x$ to remain finite at the
horizon, the canonical moment map $y$ must vanish there as well.
Let $y_0$ be its horizon value. The first column of
$T_{\rm P}$ gives
\[
 -\iota_{m_\Psi}\tw=x(1-2y)\,\dd x+2x^2\dd y .
\]
Under the scaling in \eqref{eq:twlimit}, the last term drops out
since $D_\epsilon^*\dd y=O(\epsilon)$. Hence
\[
 \rho\,\dd\rho=-\iota_{\partial_\psi}\phi_{\NH}^{\mathrm{tw}}
              =(1-2y_0)\rho\,\dd\rho,
\]
so $y_0=0$. Thus $x,y=O(\lambda)$ and $T_{\rm P}-T_{\rm C}=O(\lambda^2)$.
The differentials in \eqref{eq:Tdefinition} supply another power of
$\epsilon$, so the quadratic terms contribute only at order $\epsilon^3$
and drop out of \eqref{eq:twlimit}.

\smallskip
\noindent\textbf{2. The angular interval.}\quad
Now $y$ is a linear combination of $x_1,x_2$ independent of $x$.
By \eqref{eq:explicitmoments}, $y^{\NH}/\rho$ is therefore a
nonconstant affine function of $\hat\eta$. A common translation
of $\xi,\eta$ removes its constant term, giving
\begin{equation}\label{eq:affinematching}
 y^{\NH}=K_\eta\rho\hat\eta,\qquad
 m_\Phi=\partial_\Phi=K_\eta\partial_\varphi
 \quad\text{on the limiting base}.
\end{equation}
The ratio $\eta=y/x$ extends smoothly to the horizon, since we
can cancel a common factor of $\lambda$ and $x/\lambda$ has a
positive limit. This proves \eqref{eq:paracoordlimit}, with
\begin{equation}\label{eq:boundaryjacobian}
 \left.\det\frac{\partial(x,\eta)}
                    {\partial(\lambda,\hat\eta)}\right|_{\lambda=0}
          =\frac{\ell\kappa K_\eta}{4\Delta_2(\hat\eta)}\ne0 .
\end{equation}
By the inverse function theorem the exterior contains a region
$0<x<\delta$, $\eta\in I$, for some bounded open interval $I$.
We can thus approach $x=0$ at fixed $\eta$ anywhere in $I$.
Since $\xi=\eta-1/x$, it follows that the exterior contains
$\xi<\xi_0$, $\eta\in I$ for sufficiently negative $\xi_0$.

\smallskip
\noindent\textbf{3. Recovery of the parabolic metric.}\quad
We have extended the moment maps and $T_{\rm P}$ to the product
region. We must still recover the metric \eqref{eq:parabolic} there.
By \eqref{eq:Tmatrices}, the torus vectors
$m_\Phi-\xi m_\Psi$ and $m_\Phi-\eta m_\Psi$ are eigenvectors of
$T_{\rm P}$ with eigenvalues $x$ and $-x$, respectively. They are
therefore orthogonal. Define $F,G>0$ by their squared lengths,
\begin{equation}\label{eq:axiallengths}
 |m_\Phi-\xi m_\Psi|_h^2=xF,\qquad
 |m_\Phi-\eta m_\Psi|_h^2=xG .
\end{equation}
Orthogonality and \eqref{eq:axiallengths} give the $(\Psi,\Phi)$
block of \eqref{eq:parabolic}. Substituting its inverse in
\eqref{eq:toric} gives the $(\xi,\eta)$ block. At this stage
$F,G$ may depend on both coordinates. The vanishing of the
Nijenhuis tensor of $J$ requires
\begin{equation}\label{eq:nijenhuispara}
 N_J(\partial_\xi,\partial_\eta)
   =\frac{\partial_\eta F}{F}\,\partial_\xi
    -\frac{\partial_\xi G}{G}\,\partial_\eta=0 ,
\end{equation}
so $F=F(\xi)$ and $G=G(\eta)$ on the product region.

\smallskip
\noindent\textbf{4. Matching the two lengths.}\quad
On the torus orbits, $h/x$ tends smoothly to $h_{\NH}/\rho$
by \eqref{eq:momentnh} and \eqref{eq:radialmoment}. Let $x\to0$
at fixed $\eta\in I$, so that $\hat\eta\to\eta/K_\eta$.
The second vector in \eqref{eq:axiallengths} then approaches
$K_\eta(\partial_\varphi-\hat\eta\partial_\psi)$, the component
of $m_\Phi$ orthogonal to $\partial_\psi$ in \eqref{eq:cone}.
Hence
\begin{equation}\label{eq:angularlength}
 G(\eta)=\frac{K_\eta^2}{\rho}
 \big|\partial_\varphi-\hat\eta\partial_\psi\big|_{h_{\NH}}^2
 =K_\eta^2 G_{\NH}(\eta/K_\eta).
\end{equation}
Since $G$ is independent of $x$, this equality holds throughout
the product region.

For the first length, divide by $x\xi^2$ and use
$x=O(|\xi|^{-1})$ at fixed $\eta$. Then
\[
 \frac{F(\xi)}{\xi^2}
 =\frac1x\big|m_\Psi-\xi^{-1}m_\Phi\big|_h^2
 =\frac1\rho|\partial_\psi|_{h_{\NH}}^2+O(|\xi|^{-1})
 =1+O(|\xi|^{-1}).
 \qedhere
\]
\end{proof}

\subsection{From the curvature constraint to uniqueness}
\label{sec:master}

Lemma~\ref{lem:angular} fixes $G=G_3$ on $I$ but only the leading
behaviour of $F$ at the horizon. We now show that the angular
dependence of the sixth-order constraint \eqref{eq:master} determines
$F$ algebraically.

For the parabolic metric \eqref{eq:parabolic}, with $s=\eta-\xi=1/x$,
the scalar curvature is
\begin{equation}\label{eq:scalarpara}
 R=-s(F''+G'')-6(F'-G')-\frac{12}{s}(F+G).
\end{equation}
The exact Taylor expansion of $G_3(\eta)$ about $\xi$ gives
the equivalent expression
\begin{equation}\label{eq:scalarcubic}
 R=-\left(s\,\partial_\xi^2+6\,\partial_\xi+\frac{12}{s}\right)
    \bigl[F(\xi)+G_3(\xi)\bigr].
\end{equation}
Here we evaluate the polynomial $G_3$ in \eqref{eq:cubicG}
at $\xi$, even if $\xi\notin I$. The constraint \eqref{eq:master}
forces precisely the combination in brackets to vanish.

\begin{lemma}[Parabolic curvature obstruction]\label{lem:identity}
Let $h$ be a parabolic metric \eqref{eq:parabolic} on a product of
intervals. Suppose $G$ agrees on the angular interval $I$ with a
polynomial $G_3$ of degree at most three. If $\EE[h]=0$, then
$F(\xi)=-G_3(\xi)$ on the radial interval and $R=0$.
\end{lemma}

\begin{proof}
As shown in Appendix~\ref{app:curvature}, for each fixed $\xi$
the quantity $N(\xi,\eta):=-6s^3\EE[h]$ is a polynomial in $\eta$.
Its coefficients depend on $F(\xi)$ and its derivatives.
Since $\EE[h]=0$, the polynomial vanishes on the open interval
$I$ and hence identically.

We need only the constant term of this polynomial in powers of
$s=\eta-\xi$. This is $N(\xi,\xi)$, which is well defined even
though the metric expression \eqref{eq:parabolic} is singular at
$\eta=\xi$. All derivatives of $F$ drop out of this term, leaving
\begin{equation}\label{eq:polynomialidentity}
 0=N(\xi,\xi)=1280\bigl[F(\xi)+G_3(\xi)\bigr]^3.
\end{equation}
Thus $F(\xi)=-G_3(\xi)$ throughout the radial interval, and
\eqref{eq:scalarcubic} gives $R=0$.
\end{proof}

\begin{proof}[Proof of Proposition~\ref{prop:calabi}]
Supersymmetry requires $R=-24/(\ell^2 f)<0$ in the regular
timelike region by \eqref{eq:scalar}. This excludes the parabolic
family. Thus Lemmas~\ref{lem:norm}--\ref{lem:identity} imply that
the full base metric is of Calabi type near the horizon.

To extend this conclusion to $B_0$, choose Calabi moment maps
$x=\rho$, $y=\rho\eta$ on one such patch. These are fixed affine
combinations of $x_1,x_2$ and hence defined throughout $B_0$.
After a constant normalisation of $\tw$, the argument following
\eqref{eq:Tmatrices} gives $T=T_{\rm C}(x,y)$ on all of $B_0$.
Since $T^2=q\mathbf 1$, we also have $q=x^2$.

We can recover $\eta$ directly from the metric without dividing
by $x$. In the local angles $\psi,\varphi$ conjugate to $x,y$,
self-adjointness of $T_{\rm C}$ gives
$x\,h_{\psi\varphi}=y\,h_{\psi\psi}$. Since $h_{\psi\psi}>0$
on $B_0$, we may write
\[
 y=x\eta,\qquad
 \eta:=\frac{h_{\psi\varphi}}{h_{\psi\psi}}
      =\frac{\dd x\cdot\dd y}{|\dd x|^2},
\]
where we used \eqref{eq:toric}. Independence of the moment maps
now gives
\[
 0\ne\dd x\wedge\dd y=x\,\dd x\wedge\dd\eta.
\]
Thus $x$ never vanishes. It is positive near the horizon and hence
throughout $B_0$ by connectedness. In particular, $\tw$ is nowhere
zero there.

Set $\rho=x$. The relation $\dd y=\eta\,\dd\rho+\rho\,\dd\eta$
and the definition of $\eta$ give $\dd\rho\cdot\dd\eta=0$.
The moment maps $\rho,\rho\eta$ therefore satisfy the defining
condition for Calabi type \cite[Definition~1 and Proposition~1]{LNO22}.
In the resulting local coordinates the metric and K\"ahler form are
\begin{equation}\label{eq:calabimetric}
 \begin{split}
 h={}&\frac{\rho}{F(\rho)}\dd\rho^2
 +\frac{F(\rho)}{\rho}(\dd\psi+\eta\dd\varphi)^2
 +\rho\left[\frac{\dd\eta^2}{G(\eta)}
                           +G(\eta)\dd\varphi^2\right],\\
 J={}&\dd[\rho(\dd\psi+\eta\dd\varphi)].
 \end{split}
\end{equation}
Finally, \eqref{eq:Tdefinition} gives the hamiltonian completion
\[
 \tw+3\rho J=2\dd\bigl[\rho^2(\dd\psi+\eta\,\dd\varphi)\bigr].
\]
Thus $\Ob=0$ on $B_0$ and, by continuity, at adjacent smooth
axes wherever $\tw\ne0$.
\end{proof}

\begin{proof}[Proof of Theorem~\ref{thm:main}]
Proposition~\ref{prop:calabi} and regularity at the axes allow us to
apply the Calabi-type uniqueness theorem~\cite[Theorem~1]{LNO22},
whose proof fixes both the base and the rotation 1-form $\omega$
\cite[Lemmas~8 and~9]{LNO22}. Only this step requires an analytic
horizon when $A^2=B^2$. The spacetime is therefore locally isometric
to the supersymmetric CCLP black hole or its near-horizon geometry.
\end{proof}

\Needspace{8\baselineskip}
\section{Discussion}\label{sec:discussion}
\begingroup
\linespread{0.95}\selectfont

The near-horizon K\"ahler base of a toric supersymmetric black hole
always admits the CKY 2-form \eqref{eq:INH}. Any non-trivial CKY
2-form on the exterior base inherits both rotations and its SD part
reproduces \eqref{eq:INH} under the rescaling of Lemma~\ref{lem:norm}.
Does such a form always exist in the exterior? Under the remaining
hypotheses of Theorem~\ref{thm:main}, a positive answer to this open
question would establish local uniqueness in the toric class.

The parabolic family illustrates the role of horizon regularity.
It reproduces the full squared norm of the Calabi CKY form, yet
the angular metric function fixed by the horizon is incompatible
with the timelike supersymmetry equations. Whether other choices
of the metric functions yield supersymmetric solutions remains open.
More generally, it would be interesting to determine which of the
six families in Table~\ref{tab:families} can occur as bases of
smooth supersymmetric solitons.

The smooth half-BPS topological soliton~\cite{CGLP05} has an
orthotoric base~\cite[Section~5.1]{CLM16}. Comparing it with the
supersymmetric CCLP black hole sheds light on the spacetime
origin of hamiltonian 2-forms, a question raised
in~\cite[Section~5]{LNO24}. In Appendix~\ref{app:recovery} we
recover the SD part of the hamiltonian 2-form on the base from
the generalised closed CKY 2-form of the spacetime and the
supersymmetric data. The same construction yields the Calabi CKY
form for the black hole with unequal rotations and the orthotoric
CKY form for the soliton. This relation between the two hidden
symmetries thus holds even in the absence of a horizon. Within
the class of Theorem~\ref{thm:main}, a smooth horizon further
restricts the base to Calabi type.

It remains to determine under what conditions the construction
\eqref{eq:cky-recovery} extends to other supersymmetric solutions.
More broadly, could supersymmetry itself account for the hidden
symmetry? In both examples $\tw$ admits a hamiltonian completion, so
\eqref{eq:scalar} and \eqref{eq:obstruction} imply that it is
aligned with $G^+$ wherever $G^+\ne0$.

In the minimal gauged theory, the three 2-form bilinears of a single
Killing spinor restrict to ASD forms on the base~\cite[eq.~(3.4)]{GG03},
whereas $\tw$ is SD. The required SD direction can nevertheless be
recovered from the 1-form bilinear $V^\flat$ dual to the supersymmetric
Killing field. Indeed, by \eqref{eq:5d},
\[
 G^+=-f\left[\dd(f^{-2}V^\flat)\right]^+.
\]
A related construction occurs in four-dimensional self-dual Einstein
geometry, where the self-dual part of the exterior derivative of a
Killing 1-form is a CKY 2-form~\cite[Section~2]{ALR26}.
The expression for $G^+$ above suggests studying the differential identities of the
spinor bilinears within the framework of twisted covariant form
hierarchies~\cite{Pap20}. These hierarchies organise the identities
into generalised CKY equations with a flux-dependent connection
\cite[Appendix~A.3.1]{PB24}. A natural question is whether these
identities, together with horizon regularity, imply that $G^+$ can
be rescaled to a non-trivial solution of the ordinary CKY equation
that extends smoothly across any zeros of $G^+$.

In STU gauged supergravity, the uniqueness theorem for the
Kunduri--Lucietti--Reall black hole~\cite{KLR06} assumes locally
spherical horizons and separability of the K\"ahler base and magnetic
fields in the same coordinates~\cite{LNO24}. In the minimal theory
the Ricci form fixes the magnetic field, so its separability follows
from that of the base. With vector multiplets this is an independent
assumption. It remains to determine whether a hidden symmetry of the
base, together with supersymmetry and horizon regularity, enforces
simultaneous separability.

For the $S^1\times S^2$ and $T^3$ near-horizon geometries of the STU
theory~\cite{KL07}, the supersymmetric Killing field is everywhere null.
In the notation of Section~\ref{sec:limit}, $\Delta^{(0)}=0$, so the
rescaling \eqref{eq:hepsilon} yields no regular limiting K\"ahler metric.
Even the leading behaviour of the exterior base depends on subleading
near-horizon data~\cite[Section~5]{LNO24}. For toroidal horizons one
must also identify suitable boundary conditions at infinity. Understanding
how supersymmetry constrains the subleading data may help resolve the
longstanding question of whether smooth supersymmetric black rings
asymptotic to global AdS$_5$ exist.
\par\endgroup

\section*{Acknowledgements}

I am grateful to James Lucietti for discussions. This work was carried
out as part of a project funded by the Russian Science Foundation
(grant No.~25-72-10177).

\appendix
\Needspace{14\baselineskip}

\section{Curvature formulas and the polynomial identity}
\label{app:curvature}

To compute $N(\xi,\xi)$ in \eqref{eq:polynomialidentity}, we first show that
$N=-6s^3\EE[h]$ is a polynomial in $\eta$, where $s=\eta-\xi$.
Its value at $\eta=\xi$ then follows from the coefficient of
$s^{-3}$ in $\EE[h]$.

\smallskip
\noindent\textbf{Ricci tensor.}\quad
For the parabolic metric \eqref{eq:parabolic}, let $M$ denote
the $(\xi,\eta)$ block of the Ricci tensor. Its components are
\begin{align}
 R_{\xi\xi}
  &=-\frac{8F+4G+s(5F'-G'+sF'')}{2s^2F},
                         \label{eq:riccixixi}\\
 R_{\eta\eta}
  &=-\frac{4F+8G+s(F'-5G'+sG'')}{2s^2G},
                         \label{eq:riccietaeta}\\
 R_{\xi\eta}&=\frac{2}{s^2}. \label{eq:riccixieta}
\end{align}
The corresponding block of the inverse metric is
$A=\operatorname{diag}(sF,sG)$. The complex structure preserves
the Ricci tensor and interchanges the $(\xi,\eta)$ and $(\Psi,\Phi)$
planes. Hence the two blocks contribute equally to the traces.
We obtain
\begin{equation}\label{eq:radialcontractions}
 R=2\tr(AM),\qquad
 R_{ab}R^{ab}=2\tr[(AM)^2],\qquad
 (R^{ij})_{i,j\in\{\xi,\eta\}}=AMA.
\end{equation}
Since $\sqrt{\det h}=s^{-3}$, the Laplacian of a torus-invariant
scalar $u$ and the divergence in \eqref{eq:master} take the form
\begin{equation}\label{eq:divergence}
 \begin{aligned}
 \nabla^2 u&=s^3\partial_i\left[s^{-3}A^{ij}\partial_j u\right],\\
 \nabla^a(R_{ab}\nabla^bR)
 &=s^3\partial_i\left[s^{-3}(AMA)^{ij}\partial_jR\right],
 \qquad i,j\in\{\xi,\eta\}.
 \end{aligned}
\end{equation}

\smallskip
\noindent\textbf{Polynomial dependence on $\eta$.}\quad
Set $G=G_3$ as in \eqref{eq:cubicG}, leaving $F$ arbitrary.
In $AM$ the factors of $F$ and $G$ in the denominators of
\eqref{eq:riccixixi} and \eqref{eq:riccietaeta} cancel.
Each entry of $sAM$ is therefore a polynomial of degree at most
three in $\eta$. Substituting \eqref{eq:radialcontractions} and
\eqref{eq:divergence} into \eqref{eq:lambdaone} shows that
$s^2\lambda_1$ is a polynomial of degree at most six.
Combining $\nabla^2\lambda_1$ with
\eqref{eq:divergence}, we obtain
\begin{equation}\label{eq:appendixpolynomial}
 \EE[h]=-\frac{N(\xi,\eta)}{6s^3},
 \qquad \deg_\eta N\leq9 .
\end{equation}

\smallskip
\noindent\textbf{Evaluation at $\eta=\xi$.}\quad
Write $\eta=\xi+s$ and $S=F(\xi)+G_3(\xi)$. At fixed $\xi$ we find
\begin{align}
 R&=-\frac{12S}{s}+O(1),&
 R_{ab}R^{ab}&=\frac{40S^2}{s^2}+O(s^{-1}),\label{eq:polesone}\\
 \nabla^2R&=-\frac{48S^2}{s^2}+O(s^{-1}),&
 \lambda_1&=-\frac{136S^2}{3s^2}+O(s^{-1}).\label{eq:polestwo}
\end{align}
The two terms in \eqref{eq:master} and their sum are
\begin{align}
 \nabla^2\lambda_1&=-\frac{1360S^3}{3s^3}+O(s^{-2}),\\
 \nabla^a(R_{ab}\nabla^bR)&=\frac{240S^3}{s^3}+O(s^{-2}),\\
 \EE[h]&=-\frac{640S^3}{3s^3}+O(s^{-2}).
\end{align}
Reading off the constant term of $-6s^3\EE[h]$ gives the identity
used in Lemma~\ref{lem:identity},
\[
 N(\xi,\xi)=1280\bigl[F(\xi)+G_3(\xi)\bigr]^3.
\]

\Needspace{12\baselineskip}
\section[Hidden symmetries of the CCLP black hole and the topological soliton]%
{Hidden symmetries of the CCLP black hole\\and the topological soliton}
\label{app:recovery}

\noindent\textbf{The construction.}\quad
Let $\lambda_r,\lambda_p$ be the radial and angular eigenvalues
of $(g^{-1}K)^2$, where $K$ is the generalised closed CKY 2-form
with Maxwell torsion~\cite{KKY,Wu}. On a timelike patch where
$\dd\lambda_r\ne0$, let $J_\parallel$ be the component of $J$
on the unique $J$-invariant two-plane containing the gradient of
$\lambda_r$. Reversing the complex structure on the orthogonal
plane gives the SD 2-form $2J_\parallel-J$. This fixes the
direction of the base CKY form, while its amplitude is the
eigenvalue difference multiplied by $f$. In both examples below
we find, up to normalisation,
\begin{equation}\label{eq:cky-recovery}
 \tw=f(\lambda_r-\lambda_p)(2J_\parallel-J),\qquad f=\sqrt{-g(V,V)}.
\end{equation}

\smallskip
\noindent\textbf{The supersymmetric CCLP black hole.}\quad
For unequal rotations, $\lambda_r=r^2$ and $\lambda_p=-p^2$
in Wu's coordinates~\cite[eq.~(37)]{Wu}. With $r_+$ the horizon
radius, the norm of the supersymmetric Killing field
\cite[eqs.~(16)--(21)]{CCLP} and the Calabi radial
moment~\cite[Section~3.4]{LNO22} are
\begin{equation}\label{eq:cclp-recovery}
 f=\frac{r^2-r_+^2}{r^2+p^2},\qquad
 \rho=f(r^2+p^2)=r^2-r_+^2.
\end{equation}
Since $\dd\lambda_r=\dd\rho$, \eqref{eq:calabimetric} gives
$J_\parallel=\dd\rho\wedge(\dd\psi+\eta\,\dd\varphi)$.
Thus \eqref{eq:cky-recovery} yields the Calabi CKY form
\begin{equation}
 \tw=\rho\,\dd\rho\wedge(\dd\psi+\eta\,\dd\varphi)
       -\rho^2\dd\eta\wedge\dd\varphi .
\end{equation}

\smallskip
\noindent\textbf{The topological soliton.}\quad
The smooth half-BPS topological soliton arises in the limit
$b\to-a$ of the supersymmetric CCLP family, with the remaining
parameters fixed by regularity. In the notation of~\cite[Section~5.1]{CLM16}
we take $a=\ell/3$, $\alpha=\ell^3/27$ and charge parameter $\ell^2/9$.

Let $u$ be the squared radial coordinate in~\cite[eq.~(5.11)]{CLM16}.
The orthotoric coordinates are $\xi=27u/\ell^2$ and $\eta=\cos\theta$.
On the timelike patch $\xi>\eta$ we have~\cite[eq.~(5.14)]{CLM16}
\begin{equation}
 V=\partial_t-\frac{2}{\ell}\partial_\phi,\qquad
 f=\frac{\xi-\eta}{\xi+3}.
\end{equation}

In this limit the angular eigenvalue becomes constant and $p$
ceases to be a coordinate. We therefore return to the original
angles in Wu's potential~\cite[eq.~(38)]{Wu}. We set $p^2=a^2\cos^2\theta_{\rm CCLP}+b^2\sin^2\theta_{\rm CCLP}$
and pass to angles non-rotating at infinity as described below
eq.~(8) of~\cite{Wu}. Using~\cite[eqs.~(5.7) and (5.10)]{CLM16}
with $\theta_{\rm CCLP}=\theta/2$ gives
\begin{equation}
 K=-\frac12\dd u\wedge\dd t
 +\frac{\ell}{12}\dd\left[
 \left(u+\frac{\ell^2}{9}\right)(\dd\psi+\eta\,\dd\phi)\right].
\end{equation}
The eigenvalues and the norm factor in \eqref{eq:cky-recovery} are
\begin{equation}
 \lambda_r=\frac{\ell^2}{243}(8\xi-3),\qquad
 \lambda_p=-\frac{\ell^2}{9},\qquad
 f(\lambda_r-\lambda_p)=\frac{8\ell^2}{243}(\xi-\eta).
\end{equation}

At $\xi=3/8$, $\lambda_r$ changes sign but $\dd\lambda_r$ remains nonzero.
In the angles $\Psi=\ell^2(\phi+2t/\ell)/108$ and
$\Phi=\ell^2\psi/108$ the K\"ahler form~\cite[eq.~(3.2)]{CLM16}
splits as $J=J_\xi+J_\eta$, with
\begin{equation}
 J_\xi=\dd\xi\wedge(\dd\Psi+\eta\,\dd\Phi),\qquad
 J_\eta=\dd\eta\wedge(\dd\Psi+\xi\,\dd\Phi).
\end{equation}
Since $\dd\lambda_r\propto\dd\xi$, we have $J_\parallel=J_\xi$.
Equation~\eqref{eq:cky-recovery} gives the orthotoric CKY form
\eqref{eq:canonicalcky} with $x=\xi+\eta$ and $y=\xi\eta$,
\begin{equation}\label{eq:soliton-recovery}
 \tw=\frac{8\ell^2}{243}(\xi-\eta)(J_\xi-J_\eta).
\end{equation}

The soliton clarifies the choice of plane in \eqref{eq:cky-recovery}.
For the black hole the radial eigenvalue and the CKY norm have
the same gradient, since $\dd\lambda_r=\dd\rho$. For the soliton,
\[
 \dd\lambda_r\propto\dd\xi,\qquad
 \dd\bigl[f(\lambda_r-\lambda_p)\bigr]\propto\dd\xi-\dd\eta.
\]
It is the gradient of the radial eigenvalue that selects the plane
defining $J_\parallel$.

\end{document}